\documentclass[reprint,twocolumn,superscriptaddress,showpacs,nofootinbib,notitlepage,preprintnumbers]{revtex4-2}

\usepackage{amsmath}
\usepackage{array}
\usepackage{graphicx}
\usepackage{hyperref}
\usepackage[dvipsnames]{xcolor}
\usepackage{amsmath,amsthm,amssymb}
\usepackage{comment}
\usepackage{enumerate}

\begin{document}
\preprint{INT-PUB-26-046}
\preprint{LA-UR-26-30933}

\title{Equilibration of self-interacting neutrinos}

\author{Vincenzo Cirigliano}
\affiliation{Institute for Nuclear Theory, University of Washington, Seattle, WA 98195, USA}
\author{Duff Neill}
\affiliation{Los Alamos National Laboratory, Theoretical Division, Los Alamos, New Mexico 87545, USA}
\author{Nikoli Ralph}
\affiliation{Los Alamos National Laboratory, Theoretical Division, Los Alamos, New Mexico 87545, USA}
\affiliation{Institute for Nuclear Theory, University of Washington, Seattle, WA 98195, USA}
\author{Yukari Yamauchi}
\affiliation{Los Alamos National Laboratory, Theoretical Division, Los Alamos, New Mexico 87545, USA}
\affiliation{Institute for Nuclear Theory, University of Washington, Seattle, WA 98195, USA}

\date{\today}

\begin{abstract}

We show that closed systems of $O(10)$ neutrinos self-interacting with the full low-energy Standard Model Hamiltonian
exhibit approximate equilibration at the level of both momentum and flavor occupation numbers. 
Using plane waves in a box with periodic boundary conditions, 
we study both the approach to equilibrium and the nature of the equilibrium state. 
We investigate how the time-scale of equilibration and the size of fluctuations around equilibrium  
depend on different choices of initial states.
We find that self-interacting neutrinos satisfy the non-Abelian eigenstate thermalization hypothesis 
and the equilibrium state is well-predicted by appropriate thermal ensembles. 
These results on the equilibrium state and the fluctuations may be extrapolated to larger systems and thus have the potential 
to bridge the gap between the microscopic quantum many-body approach for neutrinos and large-scale astrophysical simulations.

\end{abstract}

\maketitle

\section{Introduction}
The core-collapse supernovae SN 1987A marks a cornerstone of neutrino astrophysics. 
Tens of neutrinos detected at the neutrino observatories confirmed that neutrinos carry away the majority of the gravitational energy released during the event, as conjectured by Colgate and White~\cite{1966ApJ...143..626C}. 
Neutrinos may have also significantly affected synthesis of heavy nuclei by altering the proton-neutron ratio. 
These observations established neutrinos as a critical component in studies of extreme astrophysical events. 

Due to the high density of neutrinos, quantum mechanical effects during their evolution  should not be neglected. 
This insight stimulated theoretical developments of various quantum mechanical treatments of neutrinos in hot and dense media (see Ref.~\cite{volpe2024neutrinosdenseenvironments} for a review).
In particular, neutrino dynamics have been studied dominantly with the so-called quantum kinetic equations (QKE)~\cite{Dolgov:1980cq,Rudzsky:1990vfu,SIGL1993423,PhysRevD.49.2710,Volpe_2013,Vlasenko_2014, Blaschke_2016, Froustey_2020}.
They provide evolution equations for the reduced one-body density matrices of neutrinos. 
While neglecting quantum correlations above the one-body level, these studies led to revealing a rich phenomenology of neutrino collective evolution. 

In parallel with these works on the QKE approach, the importance of quantum correlations beyond what QKEs capture has been investigated starting with works by Pantaleone~\cite{PhysRevD.46.510, PANTALEONE1992128}. 
Studies over the last decades have revealed that including all quantum correlations is crucial for capturing further quantum mechanical aspects of the collective evolutions of neutrinos~\cite{Bell_2003, Friedland_2003_1, Friedland_2003_2, Sawyer_2005, Friedland_2006, McKellar_2009}.
Regarding the contribution of neutrino self-interaction in such a \textit{fully} quantum mechanical approach, the so-called forward Hamiltonian, which neglects momenta-exchanging interaction, has been studied dominantly~\cite{Balantekin_2006}. 
With this forward Hamiltonian, many studies have already identified: 
regimes with substantial entanglement 
growth~\cite{Cervia:2019res,Rrapaj:2019pxz,Patwardhan:2021rej,Roggero:2022hpy,Siwach:2024jet,Hite:2026fsj}, 
non-classicality~\cite{Chernyshev:2024pqy,Froustey:2026slw}, impact on simulations of supernovae and neutron star 
mergers~\cite{Balantekin:2023ayx,Kost:2024esc,Qiu:2025kgy,Qiu:2025ybw,Kost:2025vyt,Laraib:2025uza,Laraib:2025ziz}, 
phase transitions and the so-called ``flavor-momentum-locked'' state~\cite{Neill:2024klc},
with several studies  implementing  the problem on quantum 
hardware~\cite{Hall:2021rbv, Yeter-Aydeniz:2021olz, Jha:2021itm, Amitrano:2022yyn, Illa:2022zgu, Siwach:2023wzy, Turro:2024shh, Singh:2024vpu, Spagnoli:2025etu, Tripathi:2025cok, Bleau:2026iiq, Heimsoth:2026ozm,Bleau:2026qhd}. 
Of particular interest for our discussion is Ref.~\cite{Martin:2023gbo}, which demonstrated rapid equilibration of flavor degrees of freedom for generic initial conditions in small systems, and argued that the equilibration time scales as $\sim \sqrt{N}$ in their time unit.
Furthermore, Ref.~\cite{Neill:2025zvc} demonstrated such a $\sim \sqrt{N}$ scaling with corresponding classical spin systems.  

Recently, the restriction  to 
the forward Hamiltonian in the context of quantum many-body approach was lifted~\cite{Johns_2024, Cirigliano:2024pnm}. 
In Ref.~\cite{Cirigliano:2024pnm}, the \textit{full} neutrino self-interaction that follows straightforwardly from the Standard Model in the low-energy limit was considered. 
The resulting inclusion of momentum-changing interactions revealed that neutrinos thermalize in  momentum and flavor degrees of freedom 
on a comparable time-scale. 
Further studies have explored various aspects of neutrino dynamics using the full Hamiltonian ~\cite{Cervia:2025pfg,Froustey:2026slw,Xu:2026mlq}.

The quantum many-body approach in principle provides the most accurate description of  neutrino evolution. 
However, most such studies typically have $\sim 10$ neutrinos due to the limitation of classical computing (a notable exception is Ref.~\cite{Carlson:2026mir} that addressed $\sim 100$-neutrino systems 
in a semiclassical approximation).
Therefore, in an attempt to fill the enormous gap between the quantum many-body approach and astrophysical simulations, we shall look for macroscopic information that can be verified in small systems. 
Such quantities can then be extrapolated to larger systems, and may serve as an important input for large-scale astrophysical simulations. 
The work by Martin and collaborators, Ref.~\cite{Martin:2023gbo}, showed one such possibility--if the neutrinos equilibrates in a short amount of time, the only information one needs to have is the equilibrium state and the time-scales. 
In Ref.~\cite{Martin:2023gbo}, in the context of the forward Hamiltonian, the equilibrium state of neutrino one-body observables was shown to agree with the appropriate statistical ensemble by the eigenstate thermalization hypothesis (ETH)~\cite{Srednicki:1994mfb,Srednicki:1995pt,Srednicki_1999,PhysRevA.43.2046}. 

In this work, we investigate the nature of neutrino equilibration under the full neutrino self-interaction through the lens of the non-abelian ETH (see \cite{Murthy:2022dao} and references therein).
Following up on~\cite{Cirigliano:2024pnm}, a deeper look into the nature of the equilibrium state and its identification with thermal ensembles may enable the extrapolation to larger systems.  
The rest of the paper is organized as follows: 
in Section~\ref{sec:setup} we review the neutrino Hamiltonian,  discuss its symmetries, 
and describe our setup with plane waves in a periodic box of finite volume.
In Section~\ref{sec:equilibrium}, equilibration of closed neutrino systems is discussed through  the diagonal ensemble~\cite{Rigol:2007juv}. The diagonal ensemble allows us to identify 
the equilibrium state of a closed quantum system and bound the size of fluctuations 
in local observables around the equilibrium~\cite{Short:2010jcs}. It does not 
make a statement about the  thermal nature of the equilibrium state. 
In section~\ref{sec:eth}, we answer  the question  ``what is this equilibrium state?'' 
We demonstrate that at the level of local observables  the system 
satisfies the non-abelian ETH and the equilibrium state 
is consistent with the non-abelian thermal state~\cite{Murthy:2022dao}.  
We give our  conclusions and outlook in Section~\ref{sec:discussion}.


\section{Setup}\label{sec:setup}
In this section, we give a brief overview of the neutrino full Hamiltonian and discuss its symmetries. 

\subsection{Neutrino Hamiltonian}
At energies well below the electroweak scale, we can write the neutrino Hamiltonian as 
\begin{equation}
    H=H_{\text{kin}} + H_{\nu\nu} + H_{\nu-m}
\end{equation}
where $H_{\text{kin}}$ is the kinetic term, which notably captures the vacuum oscillation effect, $H_{\nu\nu}$ is the  neutrino-neutrino interaction Hamiltonian (the ``self-interaction Hamiltonian"), and $H_{\nu-m}$ is the neutrino-matter interaction term. 
The various terms contribute to neutrino flavor evolution with different characteristic length (or time) scales. 
In the astrophysical regions with a high neutrino density, the neutrino self-interaction induces the 
fastest 
flavor conversion. 
Therefore, for the purpose of studying equilibration, we neglect the vacuum mixing  (we altogether set the neutrino mass 
to zero) and matter effects, while retaining only the neutrino self-interaction Hamiltonian, $H_{\nu\nu}$ and massless component of the kinetic energy:
\begin{align}
    H&=H_{\text{kin}} + H_{\nu\nu}
\label{eq:H1}
\\
H_{\text{kin}} &=   \int d^3x \ \bar{\nu}_\alpha (x) \left( -i \delta_{\alpha \beta}  \vec{\bf \gamma} \cdot \vec {\bf \nabla} \right) \nu_\beta (x), \,\,\,\,\
\nonumber \\
H_{\nu \nu}
&=  \frac{G_F}{\sqrt{2}} \int d^3x  \  \bar{\nu}_\alpha (x) \gamma_\mu P_L  \nu_\alpha (x) \  
\bar{\nu}_\beta (x) \gamma^\mu P_L  \nu_\beta (x)  
\nonumber
\end{align}
Here  $G_F$ is the Fermi constant,  $P_L = (1- \gamma_5)/2$ is the left chiral projector, 
and we use $\alpha, \beta \in \{e, \mu, \tau \}$ for the flavor labels. 

In terms of the creation and annihilation operators  $\hat{a}_{\alpha}^{\dagger}(\textbf{p})$ and $\hat{a}_{\alpha}(\textbf{p})$
for  neutrinos of flavor $\alpha$ and momentum $\textbf{p}$, the relevant Hamiltonians read~\cite{Cirigliano:2024pnm}
\begin{align}
H_{\text{kin}} &= \int \frac{d \textbf{p}}{(2 \pi)^3} \ |\textbf{p}| \  \Big(
\hat{a}_{e}^{\dagger}(\textbf{p}) \hat{a}_e (\textbf{p})+ 
\hat{a}_{\mu}^{\dagger}(\textbf{p}) \hat{a}_\mu (\textbf{p})
\Big) \label{eq:Hkin}
\end{align}
and
\begin{widetext} 
\begin{align}
    \begin{split}
        H_{\nu\nu} & =
        \frac{G_F}{\sqrt{2}} \sum_{\alpha,\alpha',\beta,\beta'} \int \frac{d\textbf{q}}{(2\pi)^3} \frac{d\textbf{q}'}{(2\pi)^3} \frac{d\textbf{p}}{(2\pi)^3} \frac{d\textbf{p}'}{(2\pi)^3} (2\pi)^3
        \delta(\textbf{p}+\textbf{q}-\textbf{p}'-\textbf{q}')
        \\
        & \times 
        \left(
            \hat{a}_{\alpha'}^\dagger(\textbf{p}')
            \hat{a}_{\alpha}(\textbf{p})
            \hat{a}_{\beta'}^\dagger(\textbf{q}')
            \hat{a}_{\beta}(\textbf{q})
            \frac{\delta_{\alpha'\alpha}\delta_{\beta'\beta}+\delta_{\alpha'\beta}\delta_{\beta'\alpha}}{2}
            g(\textbf{p}',\textbf{p},\textbf{q}',\textbf{q})
        \right),
    \end{split}\label{eq:Hvvcont}
\end{align}
    with
    \begin{equation}
        g(\textbf{p}',\textbf{p},\textbf{q}',\textbf{q}) = f^\dagger(\textbf{p}', \textbf{q}') \text{ }f(\textbf{p}, \textbf{q})
    \end{equation}
    \begin{equation}
        f(\textbf{p}, \textbf{q}) = \sqrt{2}
        \left(
            e^{-i\phi_{\textbf{p}}}\sin{(\frac{\theta_{\textbf{p}}}{2})}\cos{(\frac{\theta_{\textbf{q}}}{2})}
            -
            e^{-i\phi_{\textbf{q}}}\cos{(\frac{\theta_{\textbf{p}}}{2})}\sin{(\frac{\theta_{\textbf{q}}}{2})}
        \right).
    \end{equation}
\end{widetext}
In $H_{\nu \nu}$,  $\textbf{p}$ and $\textbf{q}$ are the momenta of the incoming neutrinos, while $\textbf{p}'$ and $\textbf{q}'$ are the momenta of the outgoing neutrinos. The strength of a given neutrino self-interaction is determined by $G_F$ and the $g(\textbf{p}',\textbf{p},\textbf{q}',\textbf{q})$ factor.  
We denote the polar and azimuthal angles of momentum mode $\textbf{p}$ as $\theta_\textbf{p}$ and $\phi_\textbf{p}$. 
Momentum conservation is accounted for via the $\delta(\textbf{p}+\textbf{q}-\textbf{p}'-\textbf{q}')$ factor.


\subsection{Symmetries}

Apart from a global $U(1)$ symmetry corresponding to total lepton number, the Hamiltonian in Eq.~(\ref{eq:H1}) 
is invariant under a non-abelian $SU(n_f)$ global flavor transformation $\nu_\alpha \to V_{\alpha \beta} \nu_\beta$, 
where $V \in SU(n_f)$ and $n_f$ is the number of flavors. In what follows, for concreteness 
we will focus on the $n_f=2$ case. The non-commuting  $SU(2)$ symmetry generators, 
corresponding  to conserved charges, take the familiar form 
\begin{align}
    \hat {J}_a & = \int \frac{d \mathbf{p}}{(2 \pi)^3} 
\ \left(
    \begin{array}{cc}
    \hat{a}^\dagger_e  ({\bf p}) & \hat{a}^\dagger_\mu ({\bf p}) 
    \end{array}
\right)       
\, \frac{\sigma_a}{2} 
\left(
  \begin{array}{c}
    \hat{a}_e ({\bf p})  \\ \hat{a}_\mu ({\bf p}) 
\end{array}
      \right) \\
    & \qquad\qquad \mathrm{with} \quad a = 1,2,3  \nonumber
\end{align}
in terms of the Pauli matrices $\sigma_a$ and the creation / annihilation operators. 
We have numerically verified the corresponding conservation laws 
for ${\bf \hat J}^2  = \sum_a \hat J_a^2$ and the individual $\hat J_a$.  
Following the standard $SU(2)$ notation,  we will denote by $j,m$   the quantum numbers of  the operators  ${\bf \hat{J}}^2, \hat{J}_3$, respectively.


\subsection{Hilbert space in finite volume}

We consider many-neutrino systems confined within a finite cubic box with side length $L$ and volume $V=L^3$ with periodic boundary conditions.
This results in the discretization of the single-particle momentum modes. 
Furthermore, we impose a cutoff in the magnitude of momentum modes, as done in Ref.~\cite{Cirigliano:2024pnm}.
We label the resulting available momentum modes as $\textbf{p}_i$ for $i\in\{1,2,\dots,k\}$, where $k$ is the total number of available momentum modes. 
Each 3-momentum $\textbf{p}_i$ is uniquely identified with triplets of integers $\textbf{z}_{\textbf{p}_i}$ via the relation $\textbf{p}_{i} = (2\pi/L)(\textbf{z}_{\textbf{p}_i})$.
As discussed above, we restrict our discussion to many-neutrino systems of up to two flavors, $\alpha \in\{e,\mu\}$. 
Denoting single-neutrino plane wave with momentum mode $\textbf{p}$ and flavor $\alpha$ as $|\textbf{p}, \alpha\rangle$, $N$-body occupation number basis states are characterized by $\textbf{n} = \{n_{1e}, n_{1\mu},..., n_{ke}, n_{k\mu} \}$
with  $n_{i\alpha} \in \{0,1\}$ and $\sum_{i,\alpha} n_{i\alpha} = N$:  
\begin{equation}\label{eq:sd}
    |\textbf{n}\rangle = \mathrm{S.D.} \left( \prod_{i,\alpha: n_{i\alpha} = 1} |\textbf{p}_i, \alpha \rangle \right) \;\text.
\end{equation}
The Slater determinant (S.D.) is computed from the set $\textbf{n}$ to make the basis states antisymmetric. 
Note that the basis states $|\textbf{n}\rangle$ are eigenstates of $\hat{J}_3$.

For a system of $N$ neutrinos, $n_{f}$ flavors, and $k$ momenta, the Hilbert space has a dimension of
\begin{equation}
    d_{h}=
    \begin{pmatrix}
        n_{f}\times k\\
        N
    \end{pmatrix}.
\end{equation}
For example, a system of $N=8$ neutrinos, $n_{f}=2$ flavors, and $k=35$ momentum modes, has a Hilbert space with dimension $d_{h}\sim 10^9$, which is not tractable computationally. 
As demonstrated in Ref.~\cite{Cirigliano:2024pnm}, further restrictions on the Hilbert space due to the conservation laws make it possible to exactly diagonalize the Hamiltonian of some $N\lesssim10$-systems. 
First, the total momentum is conserved at each interaction, as shown in Eq.~(\ref{eq:Hvv}). 
Second, it was shown in Ref.~\cite{Cirigliano:2024pnm} that pair-wise kinetic energy is approximately conserved for the high temperatures we are considering ($T\sim10\text{ MeV}$).  
As a consequence of these conservation laws, the sector of Hilbert space that typical initial states $|\textbf{n}\rangle$ connects is dramatically smaller than that of the whole Hilbert space, $d_h$. 
 
Regarding the Hamiltonian for a finite-sized box, we can replace the integrals over 3-momenta in Eqs.~(\ref{eq:Hkin}, \ref{eq:Hvvcont}) with finite sums over the triplets of integers using the usual relation
\begin{equation}
    \int \frac{d\textbf{p}}{(2\pi)^3} \to V\sum_{\textbf{z}_{\textbf{p}}}.
\end{equation}
We can also replace the Dirac delta function of momentum conservation with a Kronecker delta via
\begin{equation}
    (2\pi)^3\delta(\textbf{p}+\textbf{q}-\textbf{p}'-\textbf{p}') \to V\delta_{\textbf{p} + \textbf{q}, \textbf{p}' + \textbf{p}'}.
\end{equation}
We enforce total pair-wise kinetic energy conservation by adding the factor $\delta_{|\textbf{p}| + |\textbf{q}|, |\textbf{p}'| + |\textbf{q}'|}$ to the self-interaction Hamiltonian.
Defining a unit of energy as $\mathcal{E}=G_F/(\sqrt{2}V)$ and taking pairwise kinetic energy conservation into account, which we denote by adding a superscript $(K)$ to the Hamiltonian, we can rewrite the neutrino self-interaction as
\begin{widetext}
    \begin{equation}
        \label{eq:Hvv}
        \begin{split}
        H_{\nu\nu}^{(K)} =
        -\frac{\mathcal{E}}{V^2}
        \sum_{\alpha,\beta}
        \sum_{\textbf{p}',\textbf{p},\textbf{q}',\textbf{q}} 
        \hat{a}_{\alpha}^{\dagger}(\textbf{p}')
        \hat{a}_{\beta}^{\dagger}(\textbf{q}')
        \hat{a}_{\alpha}(\textbf{p})
        \hat{a}_{\beta}(\textbf{q})
        \delta_{\textbf{p} + \textbf{q}, \textbf{p}' + \textbf{q}'}\text{ }
        \delta_{|\textbf{p}| + |\textbf{q}|, |\textbf{p}'| + |\textbf{q}'|}\text{ }
        g(\textbf{p}', \textbf{p}, \textbf{q}', \textbf{q}).
    \end{split}
    \end{equation}
\end{widetext}
Note that the kinetic term, Eq.~(\ref{eq:Hkin}), is diagonal in the relevant sector of the Hilbert space after imposing the pair-wise kinetic energy conservation. 
Therefore, we drop the kinetic term and work solely with $H^{(K)}_{\nu\nu}$. 

The many-body neutrino systems used in this study are the same as those introduced in Section VI.B of Ref.~\cite{Cirigliano:2024pnm} for systems with $N=6,8,10$ neutrinos.  
While we vary the number of electron and muon neutrinos, $N_e, N_\mu$ in, our study below, the set of available momentum modes stay the same.
Key properties of these systems are summarized in Table I or Ref.~\cite{Cirigliano:2024pnm}. 

In our discussion of equilibration we will consider one-body operators of the form 
\begin{align}
    \hat N_{{\bf p},\alpha}  & = \hat{a}^\dagger_{\alpha} ({\bf p}) \hat{a}_\alpha ({\bf p})
\\  
    \hat N_{\bf p}^- & =  \hat N_{{\bf p},e} - \hat N_{{\bf p}, \mu} 
\\
    \hat N_{\bf p}^+ & = \hat N_{{\bf p},e} + \hat N_{{\bf p}, \mu} \;\text.
\end{align}


\section{Approach to equilibrium}\label{sec:equilibrium}

The long-time behavior of neutrino one-body observables in small neutrino systems has been analyzed for both the forward Hamiltonian~\cite{Martin:2023gbo} and the full Hamiltonian~\cite{Cirigliano:2024pnm} with two flavors. 
In these works, the vacuum oscillation and neutrino-matter interaction were turned off, therefore flavor mixing and/or kinetic randomization occur solely due to the neutrino self interaction.
With the forward Hamiltonian, while no kinetic randomization can occur, the flavor distribution at late time $\langle \hat N_{\bf p}^-\rangle$,  for all momentum modes ${\bf p}$,  agrees well with an appropriate grand-canonical ensemble, as predicted by the eigenstate thermalization hypothesis~\cite{Martin:2023gbo}. 
In the case of the full Hamiltonian, both momentum and flavor distributions,  $\langle \hat N_{{\bf p}}^{+/-} \rangle$, were found to converge to the values predicted by a microcanonical ensemble~\cite{Cirigliano:2024pnm}.
The equilibration occurs over the time-scale of about $\sim 10 (\mathcal{E}^{-1})$ for some systems with $N=6,8,10$ neutrinos.
The scaling of these equilibration time-scales with the number of neutrinos and other properties of the system remains an open problem. 

Taking a closer look at~\cite{Cirigliano:2024pnm}, the initial state was chosen to be a tensor product of plane waves of single-neutrino modes, with roughly an even split between the two flavors, i.e. $\sum_{\bf p}\langle \hat N_{{\bf p},e} \rangle \approx \sum_{\bf p}\langle \hat N_{{\bf p},\mu} \rangle \approx N/2$. 
Regarding momentum modes, all initial states tested had the same occupation of certain momentum modes in~\cite{Cirigliano:2024pnm}. 
Under such initial conditions, one-body observables at later times converge to  values from the appropriate thermal ensemble, and the fluctuation of these observables around the thermal predictions were found to be small~\cite{Cirigliano:2024pnm}. 
In this section, however, we demonstrate that the choice of initial state, in both momentum and flavor spaces, significantly affects the time-evolution of neutrino observables.  
Utilizing the so-called diagonal ensemble~\cite{Rigol:2007juv,Linden:2008awz,Short:2010jcs,Short:2011pvc}, we investigate the relation between the choice of initial state and fluctuations of one-body observables at later times, as well as the equilibration time-scales for the systems of $N=6,8,10$ neutrinos.

\subsection{Equilibration} 
To quantitatively investigate the equilibration  of one-body observables, following Ref.~\cite{Short:2010jcs,Short:2011pvc}, 
we bound the size of the fluctuations of these observables using the properties of the initial state. 
We begin by denoting the initial state as 
\begin{equation}
    |\psi_0\rangle = \sum_i c_i |E_i\rangle\;\text,
\end{equation}
where $|E_i\rangle$ are the Hamiltonian eigenstates.
For a Hamiltonian that has non-degenerate gaps in the energy spectrum, the long-time behavior of local observables is well approximated by the time-averaged density matrix~\cite{Srednicki:1995pt,Srednicki_1999,Linden:2008awz,Short:2010jcs,Short:2011pvc}:
\begin{equation}
    \Omega_{\psi_0} = \sum_i \left| c_i\right|^2 |E_i\rangle\langle E_i|\;\text,
\label{eq:diage}
\end{equation}
which depends on the initial state through $\{c_i\}$.
To quantify the fluctuations around the long-time average, we introduce the distance between the observable at time $t$ and its long-time average as 
\begin{equation}
    d_{\mathcal{O}, \psi_0}(t) = \left| \mathrm{Tr}\left[\rho_{\psi_0}(t) \mathcal{O}\right] - \mathrm{Tr}\left[\Omega_{\psi_0} \mathcal{O}\right] \right|\;\text,
\end{equation}
where $\rho_{\psi_0}(t) = |\psi(t)\rangle\langle\psi(t)|$ is the density matrix constructed from the pure state $|\psi(t)\rangle$ after time-evolving the initial state $|\psi_0\rangle$ for time $t$.
It is proven in Ref~\cite{Short:2010jcs} that 
\begin{equation}\label{eq:longt_obs}
    \lim_{T\rightarrow\infty}\frac{1}{T}\int_0^T \left[ d_{\mathcal{O}, \psi_0}(t) \right]^2 \le \frac{\left\| \mathcal{O} \right\|^2}{d_{\mathrm{eff}}}\;\text . 
\end{equation}
The upper  bound on the fluctuations depends on two quantities: the effective dimension $d_{\mathrm{eff}}$ and the operator norm, denoted by $\left\| \mathcal{O} \right\|$~\footnote{Ref.~\cite{Short:2011pvc} generalizes 
this bound to include the impact of degenerate gaps, with the density of energy gaps appearing on the RHS of Eq.~(\ref{eq:longt_obs}).}. 
The effective dimension,
\begin{equation}
    d_{\mathrm{eff}} \equiv \frac{1}{\sum_i \left| c_i \right|^4} = \frac{1}{\mathrm{Tr} \left[ \Omega_{\psi_0}^2 \right] }\;\text,
    \label{eq:deff}
\end{equation}
characterizes the spread of the initial states among the eigenstates of the Hamiltonian. 
It is one for energy eigenstates, and $D$ for a state that has equal (absolute value of) amplitudes for $D$ eigenstates.

\begin{figure}
    \centering
    \includegraphics[width=0.95\linewidth]{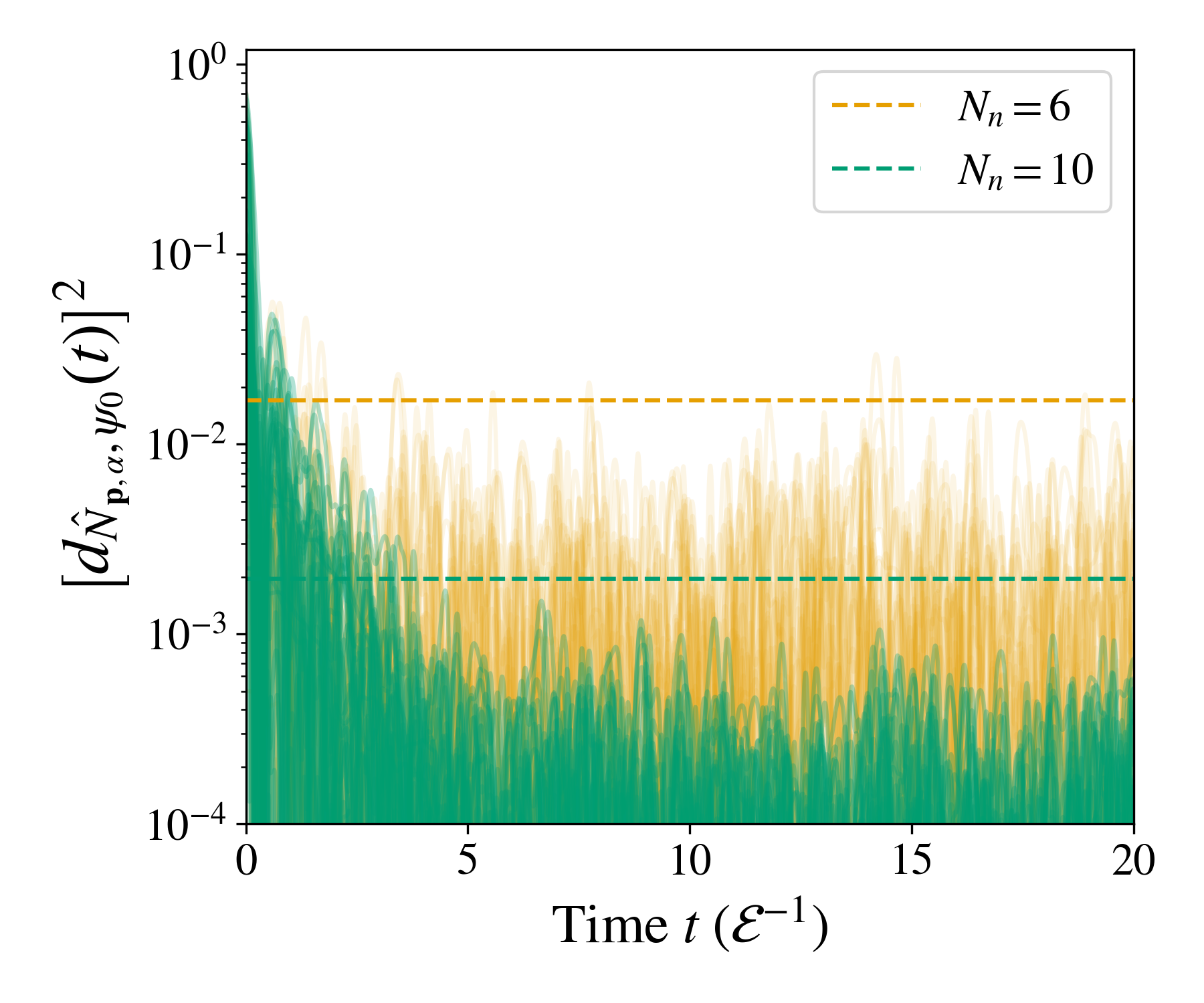}
    \caption{The distance square between the one-body observables and their predicted long-time average for all one-body modes is shown in thin solid lines. The dashed lines show the predicted bound on these fluctuations, the RHS of Eq.~(\ref{eq:longt_obs}). \label{fig:bounds_N_eg}}
\end{figure}

In Fig.~\ref{fig:bounds_N_eg}, we show the distance squared ($d^2_{\mathcal{O}, \psi_0}$ with $\mathcal{O}=\hat N_{{\bf p},\alpha}$) of one-body observables over time for all modes in 6- and 10-neutrino systems.
The initial states are constructed as the anti-symmetrized  tensor product of one-body plane waves, $|\textbf{n}\rangle$, as defined in Eq.~(\ref{eq:sd}). 
This choice of initial state was shown to exhibit convergence of $\langle \hat N_{{\bf p},\alpha}\rangle$ to a microcanonical ensemble prediction with a small fluctuation by time $t\sim 10 (\mathcal{E}^{-1})$ in~\cite{Cirigliano:2024pnm}. 
Starting from such one initial state, all $\langle \hat N_{{\bf p},\alpha}\rangle$ and their distance from the time-averaged value according to $\Omega_{\psi_0}$ are computed at every $dt=0.01~(\mathcal{E}^{-1})$ time step. 
The distance squared for all modes are shown in thin solid lines in yellow ($N=6$) or green ($N=10$). 
The bound, the dashed lines in Fig.~\ref{fig:bounds_N_eg}, is the inverse of the effective dimension, $d_{\mathrm{eff}}=58.7$ and 511.9 for the $N=6$ and 10 systems, respectively (the operator norm of $\hat N_{{\bf p},\alpha}$ is 1). 
Consequently, the bound for the $N=10$ state is lower than that of the $N=6$ state. 
What Eq.~(\ref{eq:longt_obs}) states is that the mean of $d_{\mathcal{O},\psi_0}^2$ in the time window $t=[0,\infty]$ is smaller than the bounds. 
We can observe that the statement holds even with the data from a finite time range $[0,20]~(\mathcal{E}^{-1})$.
The distance at time $t\in[5,20]~(\mathcal{E}^{-1})$ is almost always under the bound for all one-body observables in the system.  

\subsection{Bounding fluctuations}

Fig.~\ref{fig:bounds_N_eg} shows that the typical distance squared, $d^2_{N_{{\bf p},\alpha},\psi_0}$, at $t \ge 5 ~(\mathcal{E}^{-1})$ is only a factor of $O(1)$ below the bound. 
This indicates that the inverse of the effective dimension, controlling the bound, is a good metric for the fluctuation size of these one-body observables. 
Assuming that the bound on fluctuation is moderately tight, as Fig.~\ref{fig:bounds_N_eg} implies,  
the effective dimension $d_{\mathrm{eff}}$ dominantly determines the fluctuation of these one-body observables as the system size and initial conditions are varied. 
Then, one hopes to find a correlation between the effective dimension and other aspects of the systems, such as the number of neutrinos, the system volume, and momentum cutoff.
If yes, we can estimate the fluctuation size via simple properties of the system without solving the problem quantum mechanically. 
We now investigate if such a correlation exists. 

\begin{figure}[t]
    \centering
    \includegraphics[width=0.95\linewidth]{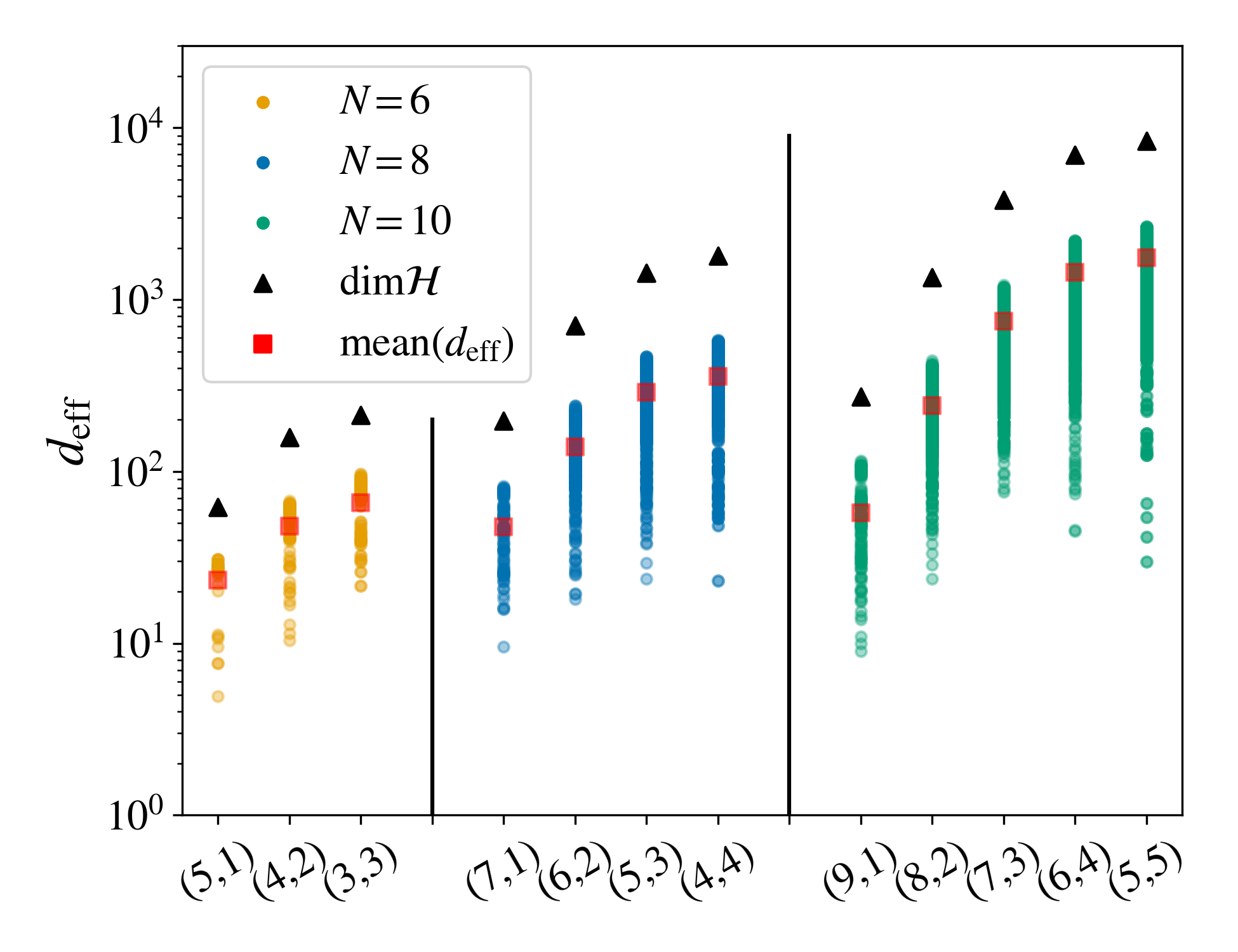}
    \caption{The effective dimension $d_{\mathrm{eff}}$ for all plane wave states for $N=6,8,10$ systems with different flavor occupation ratios. The black triangle shows the total dimension of the Hilbert spaces for each system, and the red square shows the mean of $d_{\mathrm{eff}}$. \label{fig:deff_all}}
\end{figure}

In Fig.~\ref{fig:deff_all}, we show the effective dimension of all plane-wave states $|\textbf{n}\rangle$ for systems with different total number of neutrinos $N=6,8,10$ as well as different flavor composition $(N_e, N_{\mu})$ as indicated in the horizontal axis. 
The total dimension of the Hilbert space, shown in black triangles, grows exponentially as the number of neutrinos increases.
It also increases as the flavor composition becomes closer to even. 
While the minimum $d_{\mathrm{eff}}$ does not seem to change much with $N$ and $(N_e,N_{\mu})$, the average of them, shown in red squares does. 
This implies that a typical plane wave state will have smaller fluctuations with increasing $N$ and more even partition in flavors in this model, where the set of available momentum modes is fixed. 
While the typical fluctuation size (or bound on it) can be $10^{-2}\sim10^{-1}$ for $N=6$ systems, they tend to be $10^{-3}\sim10^{-2}$ for $N=10$ systems. 
This  result holds  with fixed  momentum modes---the cutoff imposed in the momentum space directly affects the quantum many-body Hilbert space, thus the effective dimension. 

\subsection{Equilibration time-scale}
\begin{figure}[t]
    \centering
    \includegraphics[width=0.95\linewidth]{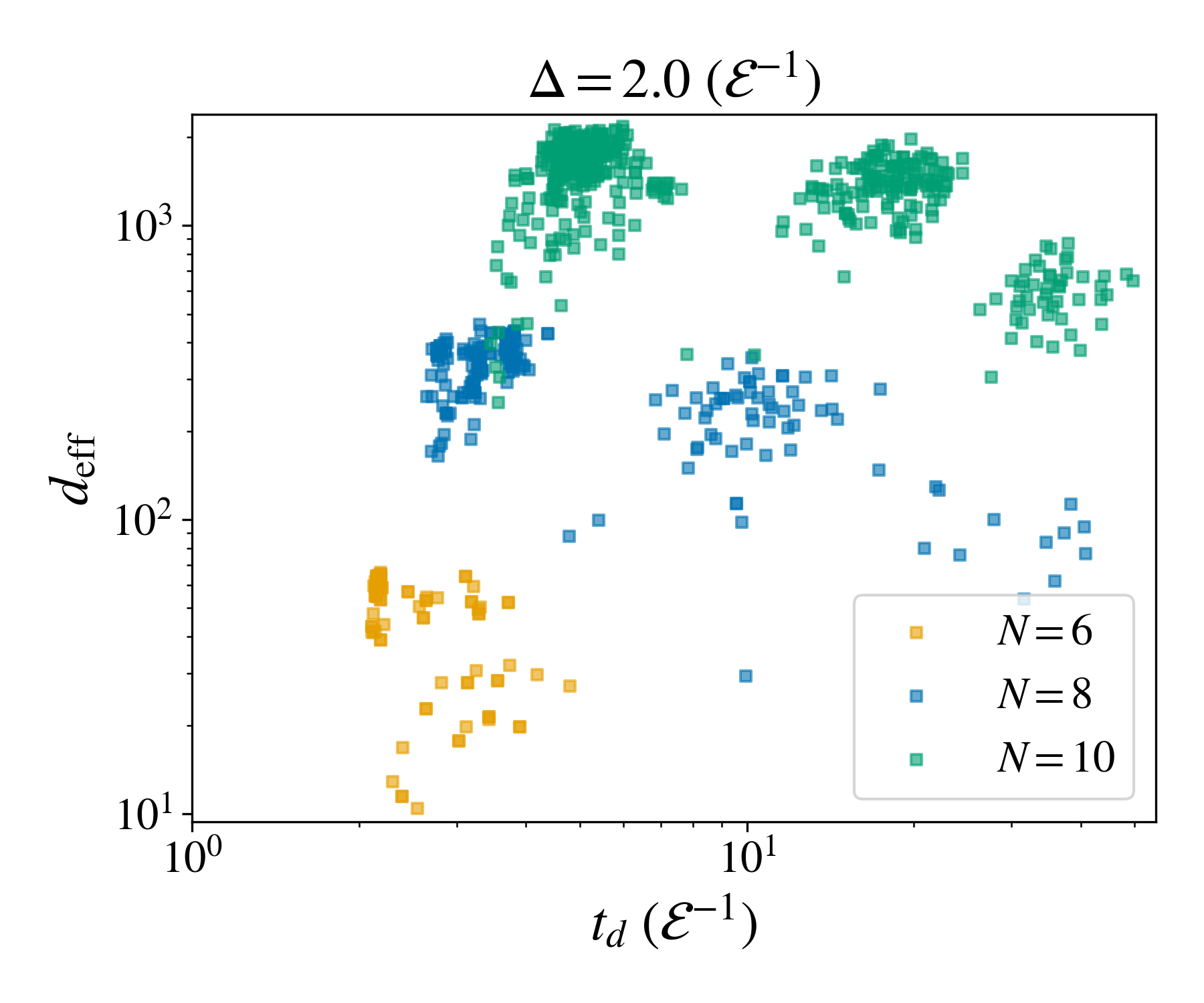}
    \caption{Correlation between the equilibration time-scale $t_d$, defined in Eq.~(\ref{eq:td}), and the effective dimension $d_{\mathrm{eff}}$ for $N=6,8,10$ systems with randomly chosen 100, 200, and 500 plane wave states  $|{\bf n}\rangle$. \label{fig:deff_t}} 
\end{figure}

Finally, we investigate the correlation between the time-scale of equilibration for the one-body observables and $d_{\mathrm{eff}}$ while varying the number of neutrinos $N$.
The bound in Eq.~(\ref{eq:longt_obs}) suggests defining an equilibration time-scale $t_d$ as the smallest time at which the average of the deviation in the time window $t\in [t_d-\Delta,t_d]$ is bounded by $1/d_{\mathrm{eff}}$: 
\begin{align}\label{eq:td}
      t_d \equiv & \min_{t} \mathrm{~s.t.~} \frac{1}{\Delta}\int_{t-\Delta}^{t}dt'~ \left[ d_{\hat N_{\bf{p},\alpha}, \psi_0}(t') \right]^2 < \frac{1}{d_{\mathrm{eff}}} \\ & \mathrm{~for~all~} (\bf{p},\alpha)\;\text. \nonumber
\end{align}
In Fig.~\ref{fig:deff_t}, these $t_d$  time-scales are shown for $N=6,8,10$ systems in yellow, blue, and green respectively. 
The flavor decomposition is fixed to $(N_e, N_{\mu}) = (4,2), (5,3), (6,4)$. 
The initial states are 100, 200, or 500 randomly drawn plane-wave states $|\textbf{n}\rangle$ for the $N=6,8,10$ cases respectively.
The time window is chosen to be $\Delta=2.0~(\mathcal{E}^{-1})$--- we have checked that 
the choice of $\Delta$ does not affect the conclusions drawn from the figure.  
The figure tells us two facts about the equilibration time-scales:

(1) First, as the number of neutrino increases, $d_{\mathrm{eff}}$ and $t_d$ both increase but very mildly for $t_d$. 
This is not surprising, as naively it takes more time for one-body observables to satisfy tighter upper  bounds. 
However, it is not possible to gain an insight on a scaling law of $t_d$ with $N$, as we have examined only $N=6,8,10$ systems. \\

\begin{figure}
    \centering
    \includegraphics[width=0.95\linewidth]{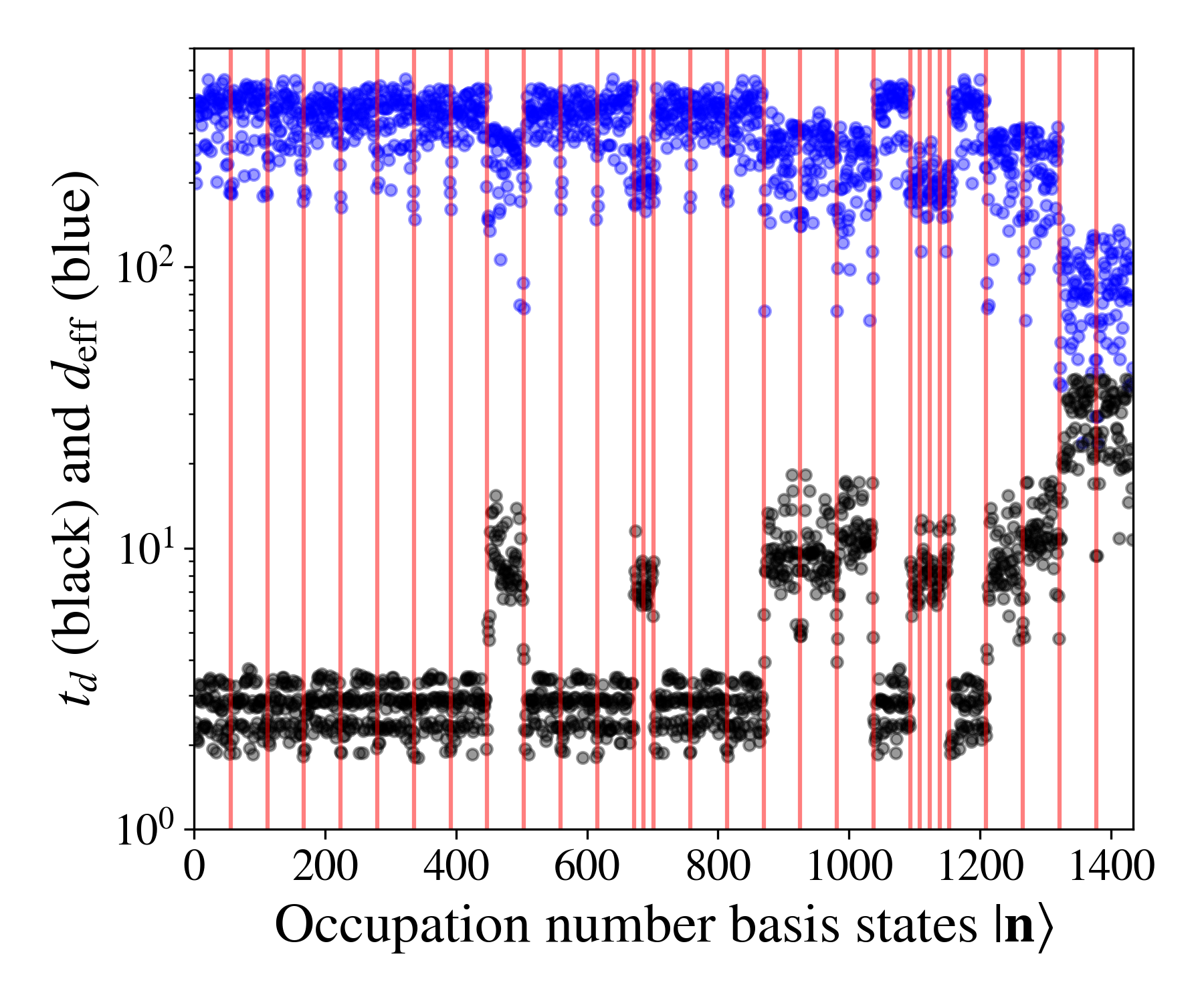}
    \caption{The time-scale $t_d$ and the effective dimension $d_{\mathrm{eff}}$ for all occupation number basis with $N=8$. \label{fig:Td_deff_n8}}
\end{figure}

(2) Second, we observe clustering of $(t_d, d_{\mathrm{eff}})$ for $N=8$ and 10.
Among these clusters, interestingly, the larger the $d_{\mathrm{eff}}$ is, and thus the smaller the bound on fluctuations is, the more quickly the equilibration occurs. 
To see what is causing the clustering of $d_{\mathrm{eff}}$ and $t_d$, we evaluate them for all plane-wave states in the $N=8, N_e=5, N_{\mu}=3$ system, part of which is shown in blue in Fig.~\ref{fig:deff_t}. 
In Fig.~\ref{fig:Td_deff_n8}, the effective dimension $d_{\mathrm{eff}}$ (in blue) and resulting time-scale $t_d$ (in black) are shown for all $N=8$ plane-wave states. 
These plane-wave states are ordered so that (i) between the two neighboring red vertical lines, the momentum occupation is the same, but the flavor assignment is different, and (ii) between different blocks created by the red lines, the momentum mode occupations are different.
It is clear from the figure that, what significantly affects $d_{\mathrm{eff}}$ and $t_d$ are not the flavor assignment but the momentum mode occupation. 
We find that, for those blocks with larger $t_d$, the total interaction strength among the initially-occupied momentum modes is small due to the smallness of the number of such pairs and/or the smallness of the potential (the $g$ factor). 
In particular for the last two blocks, which show the largest $t_d$s, there is only one pair of momentum modes that can interact among the initially occupied 8, and the interaction strength of that pair is $\sim0.29$, whereas the maximal interaction strength is 2.0. 
On the other hand, for the first eight blocks with $2\lessapprox t_d \lessapprox 4~(\mathcal{E}^{-1})$, there are either four or five pairs of momentum modes that can interact, and the total interaction strength ($\sum_{(p,q)\in \psi_0} |g(p',p,q',q)|$) is about 4.5. 
While the strength of the interaction comes rigorously from the underlying weak interaction in the Standard Model, the availability of pairs of interacting momentum mode is affected significantly by our choice of momentum modes. 
Overall, we may conclude that the clusters with large $t_d$s are due to the artifact of discretizing and regulating the momentum modes, and it may disappear once we have sufficiently large volume of the box and/or high momentum cutoff.  

In this section, we have investigated the equilibration properties of self-interacting neutrinos with the diagonal ensembles. Key findings are
\begin{itemize}
    \item The neutrino one-body observables, which collectively defines the momentum and flavor distributions of neutrinos, equilibrate rapidly ($t \lessapprox O(10)~( \mathcal{E}^{-1}$))  for $N=6,8,10$ systems. This equilibration in the finite system is guaranteed by the theorems around the diagonal ensemble~\cite{Short:2011pvc}. 
    \item With these finite systems, the fluctuation of one-body observables stay non-zero at all times. The size of the fluctuation is determined solely by the effective dimension $d_{\mathrm{eff}}$. Consequently, the more neutrinos involved, and the more evenly the two flavors are involved, the smaller the fluctuations will be. How the size of fluctuations changes with the momentum lattice is still an open question. 
    \item The equilibration time-scales, defined with the diagonal ensemble, grows with the number of neutrinos involved. Even within the same number of $N$, the time-scale depends strongly on the occupation of momentum modes at initialization. 
\end{itemize}
In the next section, we will take a closer look at the property of the diagonal ensemble, and investigate whether its 
expectation values are consistent with thermal averages,  as  predicted by the eigenstate thermalization hypothesis. 


\section{The equilibrium state} \label{sec:eth}

\begin{figure*}
    \centering
    \includegraphics[width=0.45\linewidth]{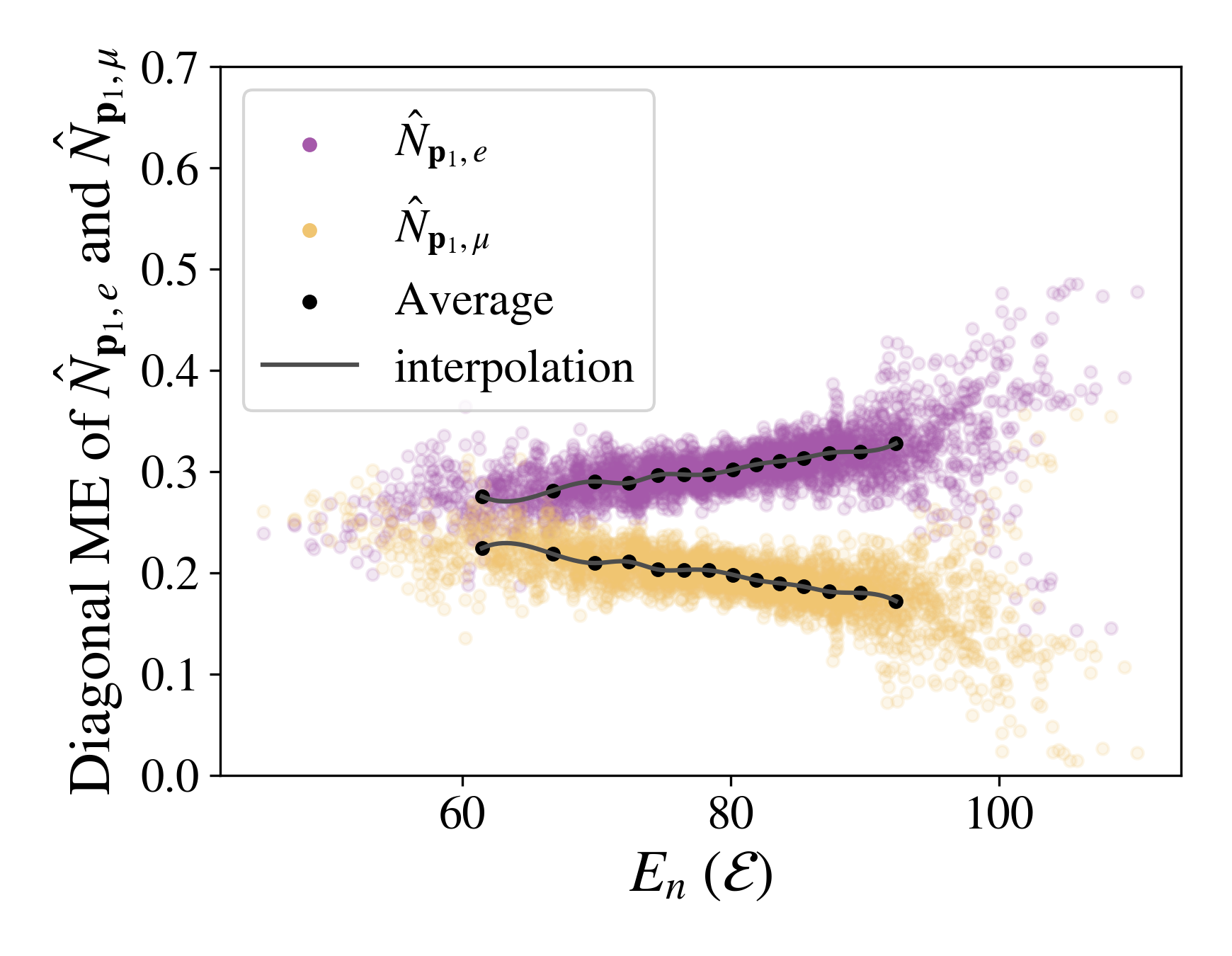}
    \includegraphics[width=0.45\linewidth]{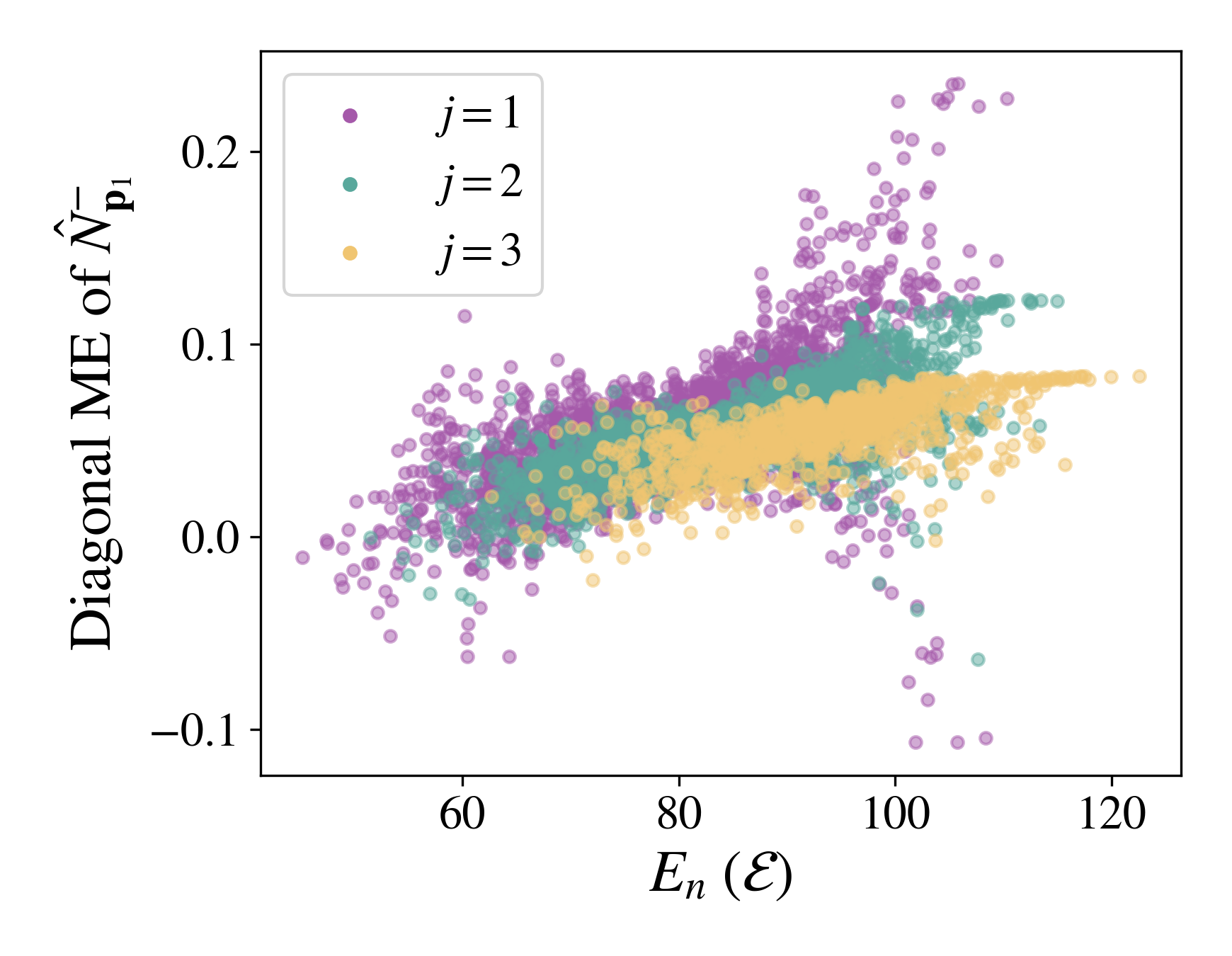}
    \caption{(Left) Diagonal elements of $\hat{N}_{\bf{p}_1,e}$ in the eigenbasis of the Hamiltonian in the sector with $(j,m)=(1,1)$. The black points are average values computed from neighboring 200 eigenstates and the solid black line interpolates the average values. (Right) Diagonal elements of $\hat{N}_{\bf{p}_1,e}$ in sectors with $j=1,2,3$ while $m$ is fixed to be 1.  \label{fig:dme}}
\end{figure*}

\subsection{Eigenstate Thermalization Hypothesis} 

The eigenstate thermalization hypothesis (ETH) concerns the behavior of local (sub-extensive) observables in the eigenstates of the Hamiltonian or states with small energy variance. 
By hypothesizing that eigenstates with close energy eigenvalues cannot be distinguished by such local operators, the ETH connects the matrix elements of the local operators with expectation values of those operators predicted by an appropriate thermal  ensemble. 

To put this observation in a more mathematical form, the ETH assumes that matrix elements of the local observables $\hat{\mathcal{O}}$ in the basis of eigenstates of the Hamiltonian $|E_i\rangle$ with corresponding eigenvalue $E_i$ satisfies 
\begin{equation}\label{eq:ethme}
    \langle E_i | \hat{\mathcal{O}}| E_j \rangle = A_{\hat{\mathcal{O}}}(\overline{E}) \delta_{ij} + e^{-S(\overline{E})/2} f_{\hat{\mathcal{O}}}(\overline{E}, \omega) R_{ij} \;\text, 
\end{equation}
where $\overline{E} = (E_i + E_j)/2$ and $\omega = |(E_i - E_j)/2|$. 
$S(\overline{E})$ denotes the thermodynamic entropy at energy $\overline{E}$. The $\hat{\mathcal{O}}$-dependent functions $A_{\hat{\mathcal{O}}}$ and $f_{\hat{\mathcal{O}}}$ are smooth, and $R_{ij}$ denote Gaussian noise with mean zero and variance one. 
From this structure, it follows that the  function $A_{\hat{\mathcal{O}}}(E)$ is the microcanonical ensemble average of $\hat{\mathcal{O}}$ at energy $E$, or the canonical ensemble value at temperature $T$ such that $E = \mathrm{Tr}\left[e^{-H/T}H\right]/\mathrm{Tr}\left[e^{-H/T}\right]$, up to corrections that will vanish in the thermodynamic limit~\cite{Srednicki:1994mfb,Srednicki_1999}.
The off-diagonal elements, $f_{\mathcal{O}}$, give the time-scale in the linear response of the system to the perturbation by the operator $\hat{\mathcal{O}}$~\cite{Srednicki_1999}.

ETH then states that the long-time average of local observables, computed in the previous section with $\Omega_{\psi_0}$, is well-approximated by $A_{\hat{\mathcal{O}}}(E)$ with $E =\langle\psi_0|H|\psi_0\rangle$.
Their fluctuations are suppressed by the size of the system, such as the number of particles involved. 
In this framework a requirement for the approximate equality  of long-time averages and  thermal averages 
to hold is that for the initial state $|\psi_0\rangle$, the  Hamiltonian variance $(\Delta E)^2 = \langle \psi_0 | H^2 |\psi_0\rangle - \langle \psi_0 | H |\psi_0\rangle^2$ is small---we will discuss this more quantitatively below.
The forward Hamiltonian of neutrinos obeys the ETH~\cite{Martin:2023gbo}.
In this section, we will investigate the thermalization of neutrinos under the full Hamiltonian from the perspective of ETH. 

Like with the forward Hamiltonian, our full Hamiltonian also has symmetries (see Sec.~\ref{sec:setup}), which brings in degeneracies in the Hamiltonian spectrum and  degenerate gaps. 
These featureas are fatal to the arguments in ETH. 
To overcome this obstacle, Murthy and collaborators established the non-Abelian ETH~\cite{Murthy:2022dao}. 
Taking spherical tensor operators $T_{q}^{(k)}$, which transform irreducibly under the global $SU(2)$ transformation, the Wigner-Eckart theorem tells us that the matrix elements read:
\begin{equation}
    \langle E_i| \ T_q^{(k)}\ |E_j \rangle = \langle j_i,m_i | j_j,m_j;k,q\rangle \langle E_i ||T^{(k)}|| E_j \rangle\;\text.
\end{equation}
Here the factor $\langle j_i,m_i | j_j,m_j;k,q\rangle$ 
is a Clebsch-Gordan coefficient. 
The reduced matrix elements $\langle E_i ||T^{(k)} || E_j \rangle$ are hypothesized to obey the ETH form:
\begin{align}\label{eq:eth_nonA}
    \langle E_i | |T^{(k)}|  | E_j \rangle &= A^{(k)}(\overline{E}, \overline{S}) \delta_{ij} \nonumber\\
    &+ e^{-S(\overline{E}, \overline{S})/2}f^{(k)}_{\nu} (\overline{E}, \overline{S}, \omega) R_{ij}\;\text.
\end{align}
Here, $\overline{S}=(j_i+j_j)/2$ and $\nu=j_i-j_j$. 
The functions $A^{(k)}$ and $f_{\nu}^{(k)}$ are hypothesized to be smooth functions of the arguments. 
The other quantities follow the same definition as those in Eq.~(\ref{eq:ethme}).
From these, it is shown in Ref.~\cite{Murthy_2019} that the late-time behavior of local observables agrees with values predicted by the non-abelian thermal state (NATS)~\cite{YungerHalpern:2019mvj}
\begin{equation}
        \hat{\rho}_{\rm NATS} = \frac{1}{Z}\ e^{-\beta \hat H + \sum_{a} \mu_a \hat{J}_a}\;\text.
        \label{eq:nats}
\end{equation}
Here $Z$ is the partition function, $\beta$ is the inverse temperature, and chemical potentials are denoted with $\mu_a$. 
In the following, we confirm that the one-body observables satisfy the ETH form by inspecting $\hat{N}_{{\bf p},f}$ as well as $\hat{N}^-_{\bf p}$, 
the latter being a pure $T_{0}^{(1)}$ spherical tensor operator.

In the rest of the section, we first investigate whether the neutrino full self-interaction exhibits the non-Abelian ETH structure for the matrix elements of one-body observables. 
Then, we examine whether the long-time behavior of one-body observables can be well-described by the appropriate non-Abelian thermal state as well as other thermal ensembles, including the micro canonical ensembles used in~\cite{Cirigliano:2024pnm}. 

\subsection{Matrix elements of one-body operators in energy eigenstates}

\begin{figure*}
    \centering
    \includegraphics[width=0.45\linewidth]{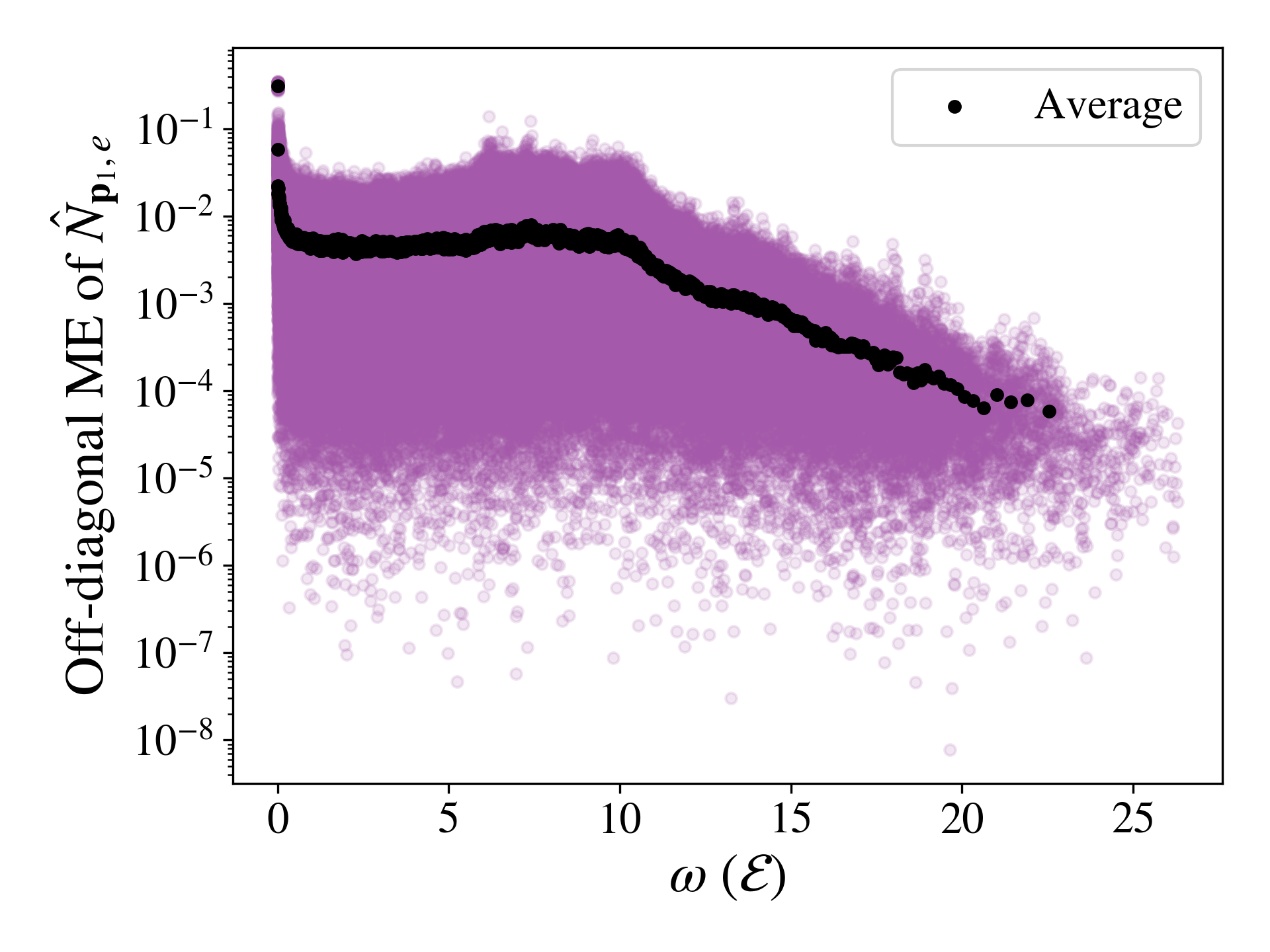}
    \includegraphics[width=0.45\linewidth]{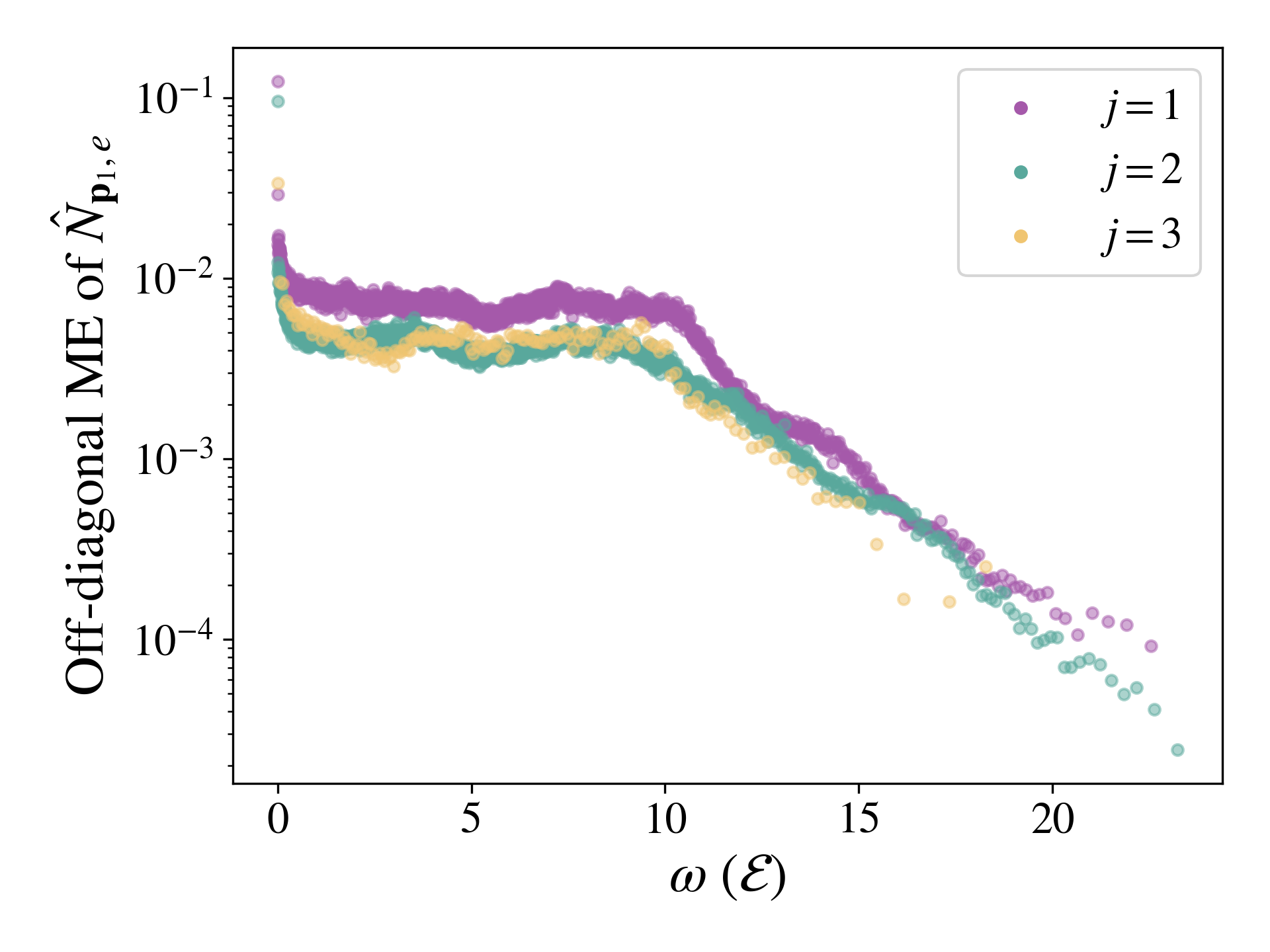}
    \caption{(Left) Off-diagonal elements of $\hat{N}_{\bf{p}_1,e}$ in the eigenbasis of the Hamiltonian in the sector with $(j,m)=(1,1)$ with $84 < \overline{E} < 86~(\mathcal{E})$. The black points are average values computed from neighboring 200 pairs of eigenstates in $\omega$. (Right) Averaged off-diagonal elements of $\hat{N}_{\bf{p}_1,e}$ in sectors with $j=1,2,3$ while $m$ is fixed to be 1. \label{fig:ome}}
\end{figure*}

We study the same 10-neutrino systems used in the previous section. 
Focusing on the sector with $(j,m)=(1,1)$, we show the diagonal matrix elements of the number operators $\hat{N}_{{\bf p},e}, \hat{N}_{{\bf p},\mu}$ for 
the first momentum mode ${\bf p}={\bf p}_1$ on the left panel of Fig.~\ref{fig:dme}.
According to the ETH condition, Eq.~(\ref{eq:ethme}), the diagonal part of the matrix elements forms a smooth function of the energy, and the left panel of Fig.~\ref{fig:dme} exhibits this feature. 
Additionally, we show the dependence of $ \hat N_{{\bf p}_1}^{-}  = 2 T_0^{(1)}$ on the quantum number $j$. 
According to the non-Abelian ETH, Eq~(\ref{eq:eth_nonA}), diagonal elements of spherical tensor operators should display a smooth behavior with $\bar S$, and the results  on the right panel of Fig.~\ref{fig:dme} indicate  this. 

Second, the off-diagonal elements of $\hat{N}_{{\bf p}_1,e}$ are shown for $N=10$ systems with the same $(j,m)=(1,1)$ sector on the left panel of Fig.~\ref{fig:ome}.  
Once averaged over the neighboring 200 data points in $\omega$, shown in black points, the off-diagonal elements also show a smooth behavior.
With $N=10$, the values of off-diagonals as well as their average have the magnitude of about $10^{-5} \sim 10^{-1}$, which is smaller than that of the diagonal elements. 
These are expected from the factor of $e^{-S(\overline{E})/2}$ in the off-diagonal of Eq.~(\ref{eq:ethme}). 
Additionally, the function decays exponentially at larger $\omega$, as required by the finiteness of $\mathrm{Tr}\left[\rho \hat{\mathcal{O}}^2\right]$ with a thermal ensemble $\rho$~\cite{Murthy_2019}. 
Like with the diagonal elements, off-diagonal elements should also show a smooth behavior as the quantum number $j$ changes. 
The right panel of Fig.~\ref{fig:ome} supports this expectation.  
With these observations, we conclude that Eq.~(\ref{eq:eth_nonA}) generally holds for one-body observables with the full neutrino self-interaction.

\subsection{Energy variance} 
That the matrix elements of one-body observables satisfy the ETH behavior,  Eqs.~(\ref{eq:ethme}) and (\ref{eq:eth_nonA}), 
implies that the long-time behavior of local observables should be reproduced by an appropriate thermal state. 
A requirement for this to be the case is that, for initial states, the variance of the energy $(\Delta E)^2$ is small~\cite{Srednicki:1995pt}.
To formulate this requirement quantitatively, we introduce the quantity $R$, 
\begin{equation}\label{eq:deltaE}
    R \equiv \frac12 (\Delta E)^2 \left| \frac{A^{''}_{\hat{\mathcal{O}}}(E)}{A_{\hat{\mathcal{O}}}(E)} \right|, 
\end{equation}
which is the ratio of the first-order correction to the leading order contribution in the long-time behavior of $\langle \hat{\mathcal{O}}\rangle$~\cite{Srednicki:1995pt}. 
Then $R \ll 1$ should be satisfied for the long-time behavior of local observables to be reproduced by the thermal state. 
Here the second-order derivative in $A^{''}_{\hat{\mathcal{O}}}$ is taken at the energy $E$ of the initial state.
In systems with a large number of particles $N$, this condition is satisfied, because typically the energy variance scales like $\Delta E \sim N^{-1/2} \langle \hat H \rangle$~\cite{Srednicki:1995pt}. 
However, in a small system like ours, whether the inequality is satisfied or not depends on the state, due to the Hamiltonian variance $\Delta E$ and behavior of $A_{\hat{\mathcal{O}}}$. 
We demonstrate this point using plane-wave states, commonly used as initial states, in the $N=10$ system.

Tensor products of single-particle plane waves do not necessarily satisfy the inequality since their energy variance can be large. 
In our 10-neutrino systems, the energy variance $\left(\Delta E\right)^2$ takes values in the range $40 \lessapprox \left(\Delta E\right)^2 \lessapprox 200~(\mathcal{E}^2)$.
To estimate the ratio $\left| A''/A \right|$, we block average and interpolate the data on the left panel of Fig.~\ref{fig:dme}.
By grouping the middle 2800 (56-2855th) eigenstates into 14 blocks of 200 neighboring states, the averaged values of $A$ within each of the 14 blocks are shown in black points in Fig.~\ref{fig:dme}.
The values of $A_{\hat{\mathcal{O}}}$ at continuous energy $E$ is estimated from the interpolation through these 14 points via a cubic spline, as shown in the black solid line.
The second derivative $A''$ is estimated by differentiating that interpolation. 

\begin{figure}
    \centering
    \includegraphics[width=0.95\linewidth]{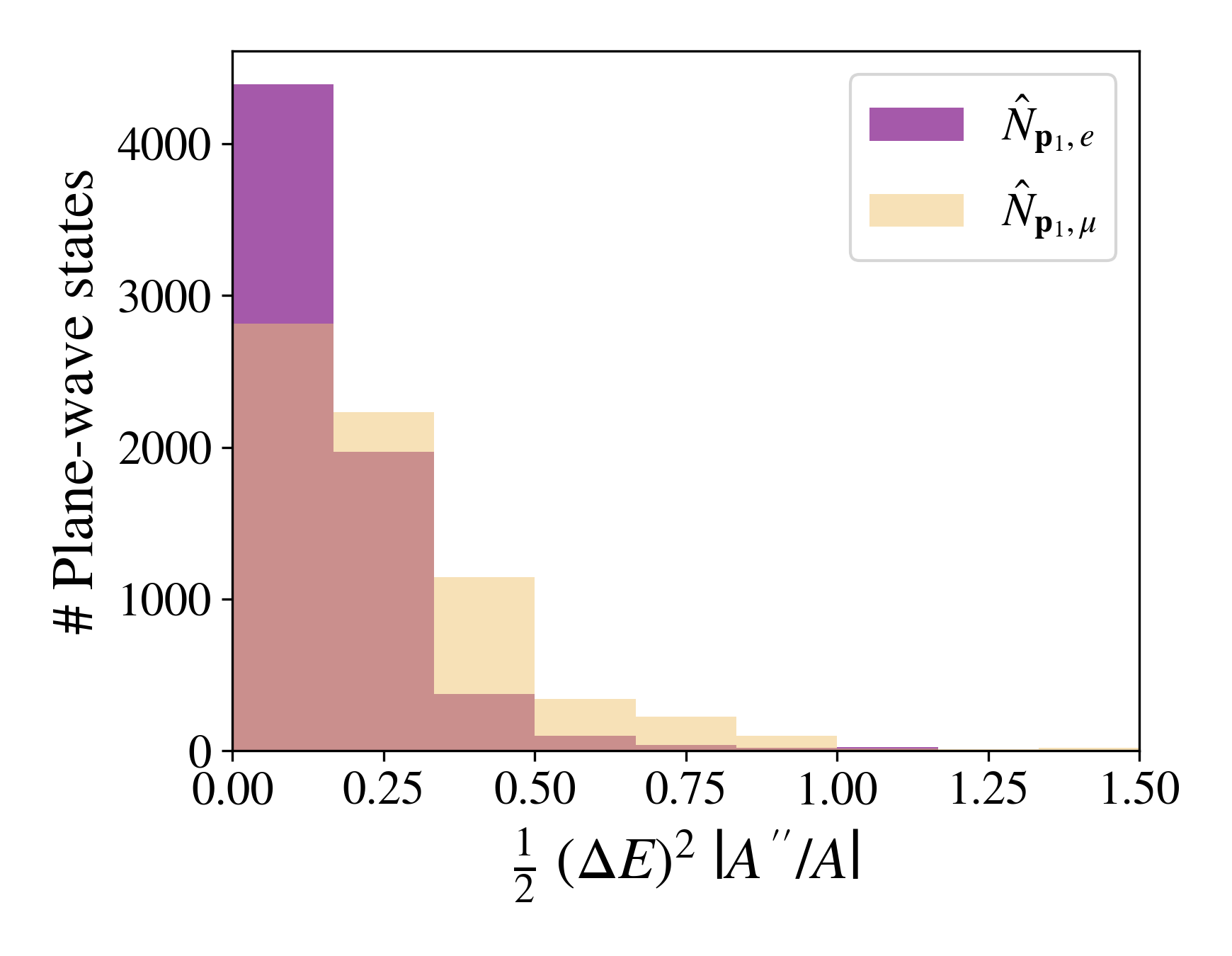}
    \caption{Histogram of $R \equiv\frac{1}{2}(\Delta E)^2 |A''/A|$ for all (6920) plane-wave states with $N=10$ and $m=1$. The function $A$s are those with $\hat{N}_{\bf{p}_1,e}$ and $\hat{N}_{\bf{p}_1,\mu}$, as shown in Fig.~\ref{fig:dme}. \label{fig:ieq}}
\end{figure}

The resulting ratio $\left| A''/A \right|$ takes values $10^{-6}  \lessapprox \left| A''/A \right| \lessapprox 0.02~(\mathcal{E}^{-2})$ for $(j,m)=(1,1), (2,1)$ and $(3,1)$. 
These values of course depend on the  averaging and interpolating procedure, so should be taken with a grain of salt. 
Using the values of $\left| A''/A \right|$ from $(1,1)$-sector, the quantity $R$ in Eq.~(\ref{eq:deltaE}) can take values as large as 1.
We show the histogram of these values for all the plane-wave states  with $N=10$ and $m=1$ in Fig.~\ref{fig:ieq}.
That a notable fraction of plane-wave states takes value $\ge 0.2$ implies that the long-time behavior of one-body observables may be well-approximated with the thermal average, however potentially with a non-negligible correction, as we investigate next. 

\subsection{Long-time versus thermal averages}

Now we compare  thermal averages with the long-time average of one-body observables, $\hat{N}_{{\bf p},\alpha}$:
\begin{equation}
    \overline{N_{\bf{p},\alpha}} \equiv \frac{1}{T_2-T_1}\int_{t=T_1}^{t=T_2} dt ~ \langle \hat N_{\bf{p},\alpha} \rangle(t)\text.
\end{equation}
The results in Fig.~\ref{fig:deff_t} show that the equilibration in $N=10$ systems can take as long as $\sim50~(\mathcal{E}^{-1})$. 
Therefore, we take $T_1 = 40~(\mathcal{E}^{-1})$ and $T_2 = 50~(\mathcal{E}^{-1})$ in the evaluation of the time-averaged $\langle N_{{\bf p},\alpha}\rangle$. 
On 200 randomly-drawn plane-wave states, the time-evolution simulation was performed as in the previous section, and the time average of all one-body observables has been evaluated.

In case of a tensor product of plane waves, which do not have definite  $\hat J^2$ quantum number, it is appropriate to use the NATS ensemble given in Eq.~(\ref{eq:nats}). 
This density matrix $\hat \rho_{\rm NATS}$ acts on the neutrino Hilbert space with a fixed $N$ and all sectors of $(j,m)$. 
The temperature $\beta$ as well as the chemical potentials are fitted by inspecting the initial state
\begin{equation}
    \langle \psi_0 | \hat{\mathcal{O}} | \psi_0 \rangle = \frac{1}{Z} \mathrm{Tr}_{(j,m)} \left( \mathcal{O} e^{-\beta \hat{H}_{\nu\nu} + \sum_i \mu_i \hat{Q}_i} \right)
\end{equation}
with operators $\hat{\mathcal{O}} = \hat{H}_{\nu\nu}, \hat{J}_x, \hat{J}_y, \hat{J}_z$. 
The subscript $(j,m)$ of the trace indicates that the trace is taken over all $(j,m)$ sectors.
In the case of our plane-wave states, which has $\langle J_x\rangle = \langle J_y\rangle=0$, it can be shown analytically that $\mu_x=\mu_y=0$~\cite{Murthy_2019}.
Therefore, we end up fitting only $\beta$ and $\mu_z$. 
In this case $\hat \rho_{\rm NATS}$ is formally identical to a grand-canonical denstity matrix $\hat \rho_{\rm GC}$, though the underlying physics is different~\cite{Murthy:2022dao}.

\begin{figure}[t]
    \centering
    \includegraphics[width=0.9\linewidth]{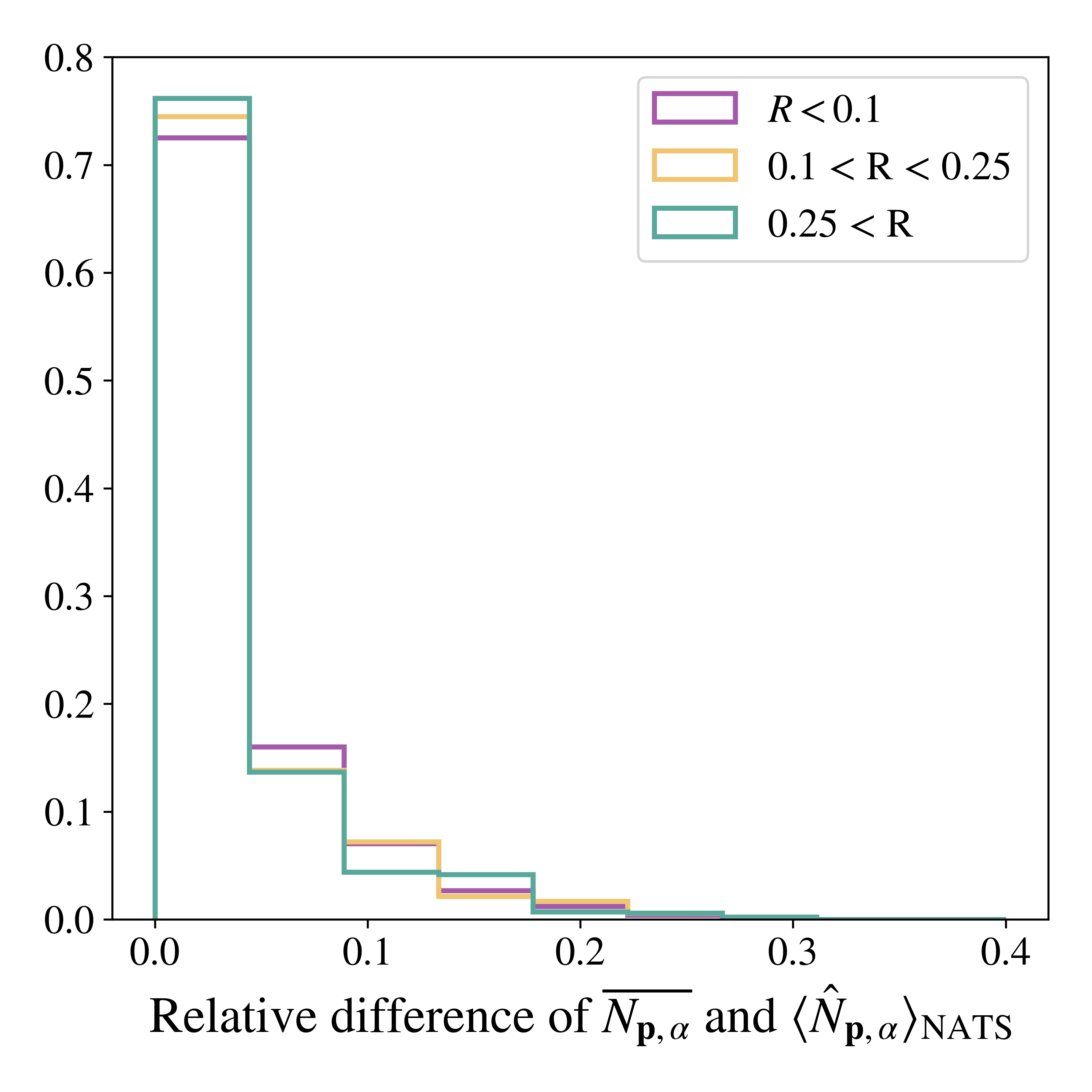}
    \caption{Histogram of the relative difference between time average $\overline{\hat{N}_{\bf{p},\alpha}}$ and NATS fit $\langle \hat{N}_{\bf{p},\alpha} \rangle_{\mathrm{NATS}}$ for 200 plane-wave initial states sorted into three ranges of $R=\frac{1}{2}(\Delta E)^2 |A''/A|$ computed in Fig.~\ref{fig:ieq}. \label{fig:therm_gc}}
\end{figure}

Upon the determination of $\beta$ and $\mu_z$, we investigate whether the long-time average $\overline{N_{{\bf p},\alpha}}$ is close to the 
NATS expectation 
\begin{equation}
    \langle \hat{N}_{{\bf p},\alpha} \rangle_{\mathrm{NATS}} \equiv \frac{1}{Z} \mathrm{Tr}_{(j,m)} \left( \hat{N}_{{\bf p},\alpha} ~ e^{-\beta \hat{H}_{\nu\nu} + \mu_z \hat{J}_z} \right) \;\text.
\end{equation}
In Fig.~\ref{fig:therm_gc}, we show the distribution of the relative distance between $\overline{N_{{\bf p},\alpha}}$ and $\langle \hat{N}_{{\bf p},\alpha} \rangle_{\mathrm{NATS}}$ for a total of 40 single modes (20 momentum modes and 2 flavors) for the 200 plane-wave initial states. 
These 200 initial states are sorted according to the ratio $R$ defined in Eq.~(\ref{eq:deltaE}) and  presented in Fig.~\ref{fig:ieq}: $R < 0.1$ (92 states), $0.1 < R < 0.25$ (87 states), and $0.25 < R$ (21 states).
The histogram in Fig.~\ref{fig:therm_gc} shows the normalized distribution of the relative difference, $2|\overline{N_{{\bf p},\alpha}}-\langle\hat{N}_{{\bf p},\alpha}\rangle|/(\overline{N_{{\bf p},\alpha}}+\langle\hat{N}_{{\bf p},\alpha}\rangle)$.
The relative difference largely falls under $10\%$ error, meaning that the NATS provides a good description of the late-time equilibrium state. 
Another interesting finding is that the distribution is very similar among the three ranges of $R=(\Delta E)^2 |A''/A|/2$, implying that the violation of the inequality in Eq.~(\ref{eq:deltaE}) does not significantly affect the thermalized behavior.  

Next, we introduce two more ensembles to describe the long time average. 
First we use the canonical ensemble 
\begin{equation}
    \langle \hat{N}_{{\bf p},\alpha} \rangle_{\mathrm{C}} \equiv \frac{1}{Z} \mathrm{Tr}_{j} \left( \hat{N}_{{\bf p},\alpha} e^{-\beta \hat{H}_{\nu\nu}} \right) \;\text,
\end{equation}
where $\beta$ can be determined by fitting  $\langle \psi_0 | \hat{H} | \psi_0 \rangle$.
This ensemble follows naturally from the fact that our plane-wave initial state is an eigenstate of $\hat J_z$.
Consequently, the trace runs over sectors with varying $j$ but for a fixed $m = \langle \psi_0 | \hat{J}_z | \psi_0 \rangle$.
We also include the comparison with the micro-canonical ensemble used in~\cite{Cirigliano:2024pnm},
\begin{equation}
    \rho_{MC,\psi_0} = \frac{1}{d_h}\sum_{i=1}^{d_h} |j\rangle \langle j | ~, 
\end{equation}
where $|j\rangle$ is all the occupation number basis states accessible from the plane-wave state $\psi_0$,  with the total of $d_h$ of them.
The micro-canonical average is computed as
\begin{equation}
    \langle \hat{N}_{{\bf p},\alpha} \rangle_{\mathrm{MC}} = \mathrm{Tr}\left[ \rho_{MC,\psi_0} \hat{N}_{{\bf p},\alpha} \right]\;\text.
\end{equation}
In Ref.~\cite{Cirigliano:2024pnm}, the microcanonical ensemble gave a good description of one-body observables for plane-wave initial states with particular choice of occupied  momenta. 

\begin{figure}[t]
    \centering
    \includegraphics[width=0.9\linewidth]{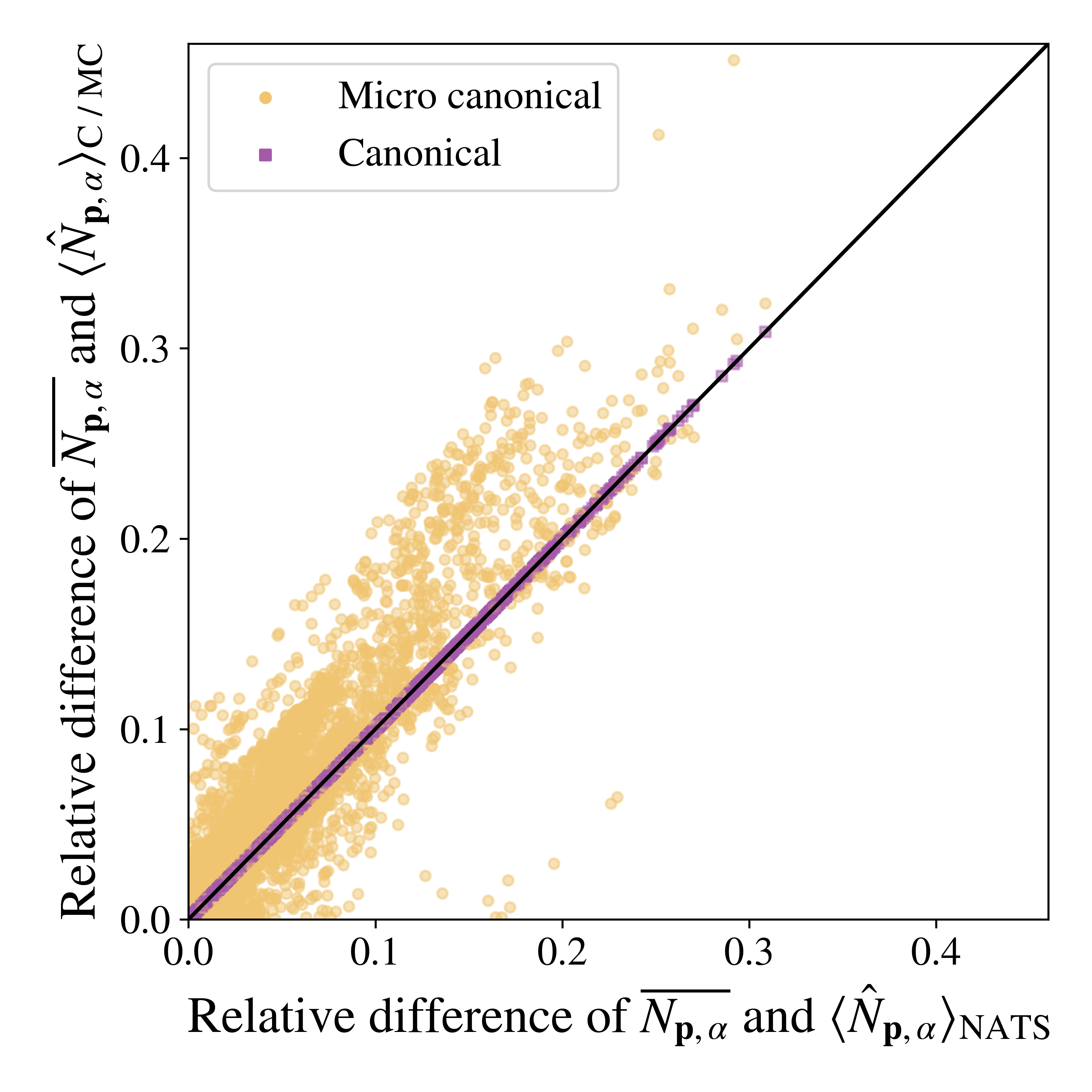}
    \caption{Comparison of relative difference between $\overline{N_{\bf{p},\alpha}}$ and NATS, canonical, and micro-canonical averages.}
    \label{fig:therm_comp}
\end{figure}

The performance of three thermal averages, $\langle \hat{N}_{{\bf p},\alpha} \rangle_{\mathrm{NATS}}$, $\langle \hat{N}_{{\bf p},\alpha} \rangle_{\mathrm{C}}$, and $\langle \hat{N}_{{\bf p},\alpha} \rangle_{\mathrm{MC}}$ is compared in Fig.~\ref{fig:therm_comp}. 
The black solid line indicates the line of equal relative difference. 
First, the canonical ensemble provides a fit that is almost identical to the  NATS one -this is not surprising.
Second, the micro-canonical fit overall does worse compared to the canonical fit.
Again, this is not very surprising, given that the micro-canonical ensemble is constructed from all states in the sector regardless of their energies. 
This choice of micro-canonical ensemble was justified in~\cite{Cirigliano:2024pnm} with the separation of energy scales between the kinetic and potential energies, and it describes the equilibrium values surprisingly well. 
However, following the non-Abelian ETH~\cite{Murthy_2019}, the NATS ensembles tend to provide a more accurate result even in such small systems. 

\section{Discussion}\label{sec:discussion}

Throughout this paper, we have studied the equilibration of  
quantum many-neutrino systems, 
with time evolution induced by  
the full neutrino self-interaction Hamiltonian. 
We focused our attention on 
finite systems with $N=6, \text{ }8, \text{ and } 10$ neutrinos. 
We considered as initial states the plane-wave states confined to a finite box with periodic boundary conditions. 
In this setup, we have investigated  both the approach to equilibrium  (including fluctuations about it)
and the nature of the late-time equilibrium state.  
Our main new findings can be summarized as follows:

\begin{itemize}

\item  The inverse of the effective dimension $1/d_{\text{eff}}$,  defined in Eq.~(\ref{eq:deff}), is a good metric for the size of the long-time fluctuations of the one-body observables. 
This means that the size of the fluctuations  goes down as one increases the number of neutrinos or uses a flavor state more evenly split between the  two flavors. 

\item  The equilibration time-scale $t_d$,  defined in Eq.~(\ref{eq:td}), 
depends on certain properties of the initial state. 
First, we find that $t_d$ increases with the number of neutrinos $N$. Even at fixed $N$, we find that $t_d$ 
strongly depends on the occupation of momentum modes at the initial time. 
\footnote{Additionally, we observed a clustering of $(t_d, d_{\text{eff}})$, which we conclude is due to the artifact of discretizing 
and regulating the momentum modes, and which may disappear once our volume box is sufficiently large and/or with a high enough momentum cutoff.}

\item  In the limit of $m_\nu=0$ (adopted here and relevant for the densest regions in supernovae)  
the Hamiltonian of the system is symmetric under the flavor group $SU(2)$.  
This invariance implies degeneracies in the spectrum,  which are incompatible with standard eigenstate thermalization 
hypothesis (ETH) arguments.   
We find that {\it massless self-interacting neutrinos satisfy the non-Abelian eigenstate 
thermalization hypothesis}~\cite{Murthy:2022dao} by numerically demonstrating 
the required properties of matrix elements of the occupation number operators between energy eigenstates.

\item  The long-time equilibrium state is  predicted  
by the non-abelian thermal state (NATS) density matrix~\cite{YungerHalpern:2019mvj,Murthy:2022dao} 
at the few percent level. 
The NATS ensemble tends to provide a more accurate match 
than the microcanonical ensembles, with the canonical  and NATS ensembles leading to almost identical results. 
Although the micro-canonical fit does worse when compared to the canonical and NATS fits, it describes the equilibrium values very well.

\end{itemize}

Some of the features observed in our study of few-body neutrino systems, such as the relatively rapid equilibration  are expected to hold for other small systems with short-range interactions, including cold atoms~\cite{Carlson:2026}.
Our results on the equilibrium state and the 
size of the fluctuations may be extrapolated to larger systems
and have the potential to bridge the gap between the microscopic 
quantum many-body approach for neutrinos and large-scale astrophysical simulations, 
which typically rely on a QKE description of neutrinos. 
The next steps towards bridging the above-mentioned gap  
should include  the study of larger neutrino systems ($N\gg10$) 
and  more realistic, possibly non-homogeneous,  initial conditions. 
\\

\begin{acknowledgements}
We thank Joe Carlson, Ivan Chernyshev, Julien Froustey, Zoha Laraib, Scott Lawrence, and Josh Martin for insightful discussions. 
Parts of this work were motivated and inspired by discussions at the 
INT Program 23-2 ``Astrophysical neutrinos and the origin of the elements" and the 
IQuS workshop ``Bridging the gap: Thermalization, from Cold Atoms to Hot Quantum Chromodynamics".

V.C., N.R, and Y.Y. were supported by the INT’s U.S. Department of Energy grant No. DE-FG02-00ER41132. 
D.N. was supported by the Laboratory Directed Research and Development (LDRD) program of LANL and by the Office of Nuclear Physics, U.S. Department of Energy.
N.R. was additionally supported by the N3AS’s National Science Foundation award No. 2020275 and subsequently by the LDRD program of LANL under project number 20260260ER and the U.S. Department of Energy, Office of Science, Office of Workforce Development for Teachers and Scientists (WDTS) under the Science Undergraduate Laboratory Internships (SULI) program.
Y.Y. was subsequently supported  by a Darleane C. Hoffman fellowship from the LANL LDRD program. LANL is operated by Triad National Security, LLC, for the National Nuclear Security Administration of the U.S.~Department of Energy (Contract No.~89233218CNA000001).
This document has been approved for unlimited release, and was assigned LA-UR-26-30933.
\end{acknowledgements}

\bibliographystyle{apsrev4-2}
\bibliography{refs}
\end{document}